\documentclass[11pt,a4paper]{article}

\usepackage[margin=25mm]{geometry}
\usepackage[T1]{fontenc}
\usepackage{lmodern}
\usepackage{graphicx}
\usepackage{amsmath,amssymb}
\usepackage{booktabs}
\usepackage{algorithm}
\usepackage{algpseudocode}
\usepackage{placeins}
\usepackage[authoryear,round]{natbib}
\usepackage[hidelinks]{hyperref}

\hypersetup{
  pdftitle={slisvg: A Lightweight SVG-Based Visualization Library for Two-Dimensional Scalar and Vector Fields},
  pdfauthor={Kodai Fukumoto, Ryosuke Nakashima, Akira Kageyama},
  pdfkeywords={Scientific visualization, SVG, Scalar fields, Vector fields}
}

\title{slisvg: A Lightweight SVG-Based Visualization Library for Two-Dimensional Scalar and Vector Fields}
\author{
  Kodai Fukumoto\thanks{\texttt{266x071x@stu.kobe-u.ac.jp}},
  Ryosuke Nakashima\thanks{\texttt{r.nakashima.geophysics@gmail.com}},
  and Akira Kageyama\thanks{\texttt{kage@port.kobe-u.ac.jp}}
  \\[1ex]
  Graduate School of System Informatics, Kobe University
  \\
  Rokkodai 1-1, Kobe 657-8501, Japan
}
\date{}
\begin{document}
\maketitle

\begin{abstract}
We present \texttt{slisvg}, a Fortran library for generating Scalable Vector Graphics (SVG) files directly from two-dimensional slice data produced by numerical simulations.
Unlike workflows that first render raster images and then convert them to vector formats, \texttt{slisvg} represents visualization elements such as contour paths, filled regions, and vector-arrow glyphs as structured SVG objects.
This representation preserves image quality under magnification and allows the resulting files to be viewed in standard web browsers without dedicated visualization software.
The library supports filled contours, contours on non-rectangular slice domains, reusable arrow glyphs for vector fields, and animated arrow glyphs that convey vector direction dynamically.
We also provide a browser-based viewer for browsing large collections of SVG slice images using sliders for slice position and time step.
Using a sample time-dependent vector field, we measure plot time, output file size, and peak memory usage for \texttt{slisvg}, and examine how the viewer's memory use varies with glyph density and the number of SVG files.
Together, the library and viewer provide a lightweight workflow for inspecting scalar and vector fields in time-dependent three-dimensional simulations, especially when many cross-sectional images must be generated and compared.
\end{abstract}

\noindent\textbf{Keywords:} Scientific visualization, Scalable Vector Graphics (SVG), Contour visualization, Vector field visualization, Browser-based viewer

\section{Introduction}  \label{230119182344}

Visualization images are increasingly viewed on displays with widely different resolutions and sizes, ranging from desktop monitors to smartphones.
Raster image formats, such as PNG (Portable Network Graphics) and JPEG (Joint Photographic Experts Group), represent images as arrays of pixels.
They are therefore not ideal when smooth curves, sharp boundaries, or fine graphical elements must be inspected under magnification.
Vector graphics formats, by contrast, describe graphical objects geometrically and can preserve image quality when the image is scaled.

Scalable Vector Graphics (SVG) is an XML (Extensible Markup Language)-based language for representing two-dimensional graphics~\citep{W3CSVG11, David_Eisenberg2014-sv}.
It is widely supported by standard web browsers and can describe not only paths, polygons, and text, but also grouped objects and simple animations.
These features make SVG attractive for scientific visualization, especially when visualization results contain structured graphical elements such as contour lines, filled regions, or vector glyphs.

In numerical simulations, two-dimensional slice data extracted from three-dimensional or higher-dimensional fields are often used to inspect scalar and vector quantities.
General-purpose visualization applications, such as ParaView~\citep{AHRENS2005717} and VisIt~\citep{childs2012visit}, provide powerful tools for generating such visualizations and exporting images in various formats.
It is also possible to convert raster images to SVG using external converters.
However, converting a raster image after rendering does not recover the structured graphical elements generated by the visualization algorithm, such as contour paths, filled regions, or reusable glyph objects.
To take advantage of the SVG format, these elements should be generated directly as SVG objects.

For simulation workflows, direct generation also avoids the need to pass slice data through a separate plotting or visualization environment before producing the final images.
Such an external workflow may require intermediate data files, additional scripts, and repeated loading of data when many variables, slice positions, and time steps are visualized.
By contrast, \texttt{slisvg} can be called directly from a Fortran simulation or post-processing program, allowing SVG images to be generated within the same workflow.
This direct generation also preserves the graphical structure of contour paths and vector glyphs, so that these objects can later be grouped, edited, or animated without rerunning the simulation or visualization procedure.

In this paper, we present \texttt{slisvg}, a Fortran library for directly generating SVG files from two-dimensional slice data produced by numerical simulations.
The library supports filled contours of scalar fields, contours on non-rectangular slice domains, arrow glyphs for vector fields, and animated arrow glyphs that convey vector direction dynamically.
The primary target users of \texttt{slisvg} are researchers who maintain Fortran-based simulation or post-processing codes and need to generate many two-dimensional slice visualizations of scalar and vector fields.
The library is intended to allow such users to produce structured SVG output directly from their existing Fortran workflow without requiring detailed knowledge of SVG.
Because \texttt{slisvg} can be called directly from a Fortran simulation code, it can also be used for in situ visualization~\citep{Ma2007-bn}.
Because the output files are standard SVG files, they can be displayed in web browsers or SVG viewers without dedicated visualization software.
The direct SVG representation also makes it possible to preserve smooth graphical elements during zooming and to reuse SVG features such as grouping, filling, and animation.

A useful example is contour visualization of a scalar field.
In a raster-based workflow, filling the interior of a closed contour requires identifying and coloring the pixels inside the contour.
In an SVG-based workflow, by contrast, a closed contour can be represented as a path whose interior is filled by the standard SVG \texttt{fill} attribute.
This difference becomes particularly useful for slice domains with non-rectangular boundaries, where open contour segments must be connected to boundary paths to form fillable regions.
Similarly, vector-field visualization can benefit from the object-based structure of SVG.
An arrow glyph can be defined as a group of simple graphical elements and then reused at many grid points with different positions, orientations, and scales.
By organizing multiple arrow glyphs into groups, it is also possible to thin them out in an SVG file without regenerating it.
Moreover, by animating the arrowhead along the shaft, the direction of the vector can be conveyed within a single SVG file.

These examples illustrate that the advantages of SVG for scientific visualization are not only that it preserves image quality under magnification, but also that it retains the semantic structure of graphical elements.
However, this structure can be largely lost in SVG files exported by many existing visualization tools, such as gnuplot (\url{http://gnuplot.info/index.html}) and Matplotlib~\citep{Hunter2007-nz}.
In such files, a structured graphical element is often flattened into multiple unrelated \texttt{path} elements, multiple elements are sometimes combined into a single element, or the same glyph is repeatedly written as independent elements without reusing it.
In contrast, \texttt{slisvg} is designed to retain this semantic structure.
Therefore, helpful features for visualization in numerical simulations, including grouped and animated arrow glyphs, are realized in \texttt{slisvg}.
This design concept paves the way for future extensions that maximize the benefit of SVG. 

We also introduce a browser-based viewer for browsing large collections of SVG slice images generated by \texttt{slisvg}.
The viewer allows users to load a local folder of SVG files and inspect them using sliders for slice position and time step.
This provides a lightweight workflow for examining time-dependent simulation data without installing a dedicated visualization application. 

This paper is organized as follows.
Section~\ref{sec:related} briefly reviews related work on data visualization with the SVG format.
In Section~\ref{sec:implementation}, we describe the implementation of \texttt{slisvg}.
Section~\ref{sec:viewer} introduces the browser-based viewer for the generated SVG images.
Section~\ref{sec:performance} evaluates the performance of \texttt{slisvg} and the viewer.
Finally, Section~\ref{sec:summary} concludes the paper.

\section{Related work}\label{sec:related}

SVG has been used in several areas of scientific and data visualization because it provides scalable, platform-independent graphics that can be displayed in standard web browsers.
One representative example is Web GIS (Geographic Information System).
The Geography Markup Language (GML), which is also based on XML, describes geographic information, and SVG has been used to display GML data as maps in web browsers~\citep{Peng2004-mh}.
SVG output has also been adopted in several tools for omics data visualization~\citep{Crabtree2014-wr,Chao2015-fu,Hao2020-pg}.
These examples demonstrate the usefulness of SVG for representing complex scientific graphics as editable vector objects.

General-purpose scientific visualization systems, such as ParaView~\citep{AHRENS2005717} and VisIt~\citep{childs2012visit}, provide powerful environments for analyzing large numerical simulation data.
They support a wide range of visualization methods, including contour plots, volume rendering, vector-field visualization, and interactive exploration of time-dependent data.
Such systems are suitable for general analysis workflows, especially when users need interactive three-dimensional visualization and advanced data processing.
The aim of the present work is different: we focus on a lightweight method for directly exporting two-dimensional slice visualizations as structured SVG files from simulation or post-processing programs.

Plotting tools such as gnuplot (\url{http://gnuplot.info/index.html}) and Matplotlib~\citep{Hunter2007-nz} can export publication-quality figures in vector formats.
In particular, Matplotlib can also draw contours on non-rectangular regions using \texttt{clipPath} elements in SVG.
However, their purpose differs from that of \texttt{slisvg}: they are not lightweight Fortran libraries for generating large numbers of structured SVG slice images directly from simulation grids.
Structured SVG is particularly effective for in situ visualization~\citep{Ma2007-bn} within long-time integrations evolving multiple dependent variables.
In such cases, numerous images are generated during the numerical simulation.
Structured SVG can reduce their file sizes by removing redundant representations and facilitate editing graphical elements without rerunning computationally expensive simulations.

More closely related workflows include plotting libraries that can generate contour and vector-field visualizations directly in vector formats.
For example, Matplotlib provides an SVG backend and supports both contour and quiver plots, while PLplot provides Fortran interfaces and an SVG output driver~\citep{PLplot}.
These libraries are general-purpose plotting systems in which SVG is one of several output formats.
In contrast, \texttt{slisvg} is designed specifically around structured SVG output from simulation slice data: contour paths, reusable arrow glyphs, and animation-related elements are represented explicitly as SVG objects so that they can subsequently be manipulated or animated without regenerating the visualization.

SVG is also a central component of web-based data-driven visualization.
For example, D3.js (Data-Driven Documents)~\citep{bostock2011d3} allows users to create dynamic visualizations by binding data to the Document Object Model (DOM) and generating graphical elements such as SVG paths, shapes, and text.
This approach is highly flexible for interactive web applications.
However, such frameworks are not primarily intended as libraries to be called from numerical simulation codes written in Fortran, nor do they directly address the generation of large numbers of slice images from structured simulation grids.

Table~\ref{tab:comparison} summarizes the main differences between \texttt{slisvg} and representative visualization tools in terms of features that are particularly relevant to the intended simulation workflow.

ParaView and VisIt can be called from Fortran-based simulation code for in situ visualization only through their dedicated interfaces, Catalyst~\citep{Ayachit2021} and Libsim~\citep{2386230.2386245}, respectively.
Matplotlib can also be called from Fortran only indirectly, for instance, through forpy (\url{https://github.com/ylikx/forpy}).
For gnuplot, users need to spawn a separate gnuplot process in order to call it from numerical simulation code written in Fortran for in situ use.
As for structured SVG output, ParaView embeds slices as raster images even in its SVG files, and VisIt does not support SVG output.
PLplot can largely lose the semantic structure of SVG, as Matplotlib and gnuplot do.
In addition, gnuplot represents contours on non-rectangular domains by masking grid points with invalid values, leading to stepped boundaries.
In PLplot, diagonal boundaries need a user-defined function that specifies the valid domain (available in the C API).
D3.js also requires manual handling by users, such as masking grid points or constructing \texttt{clipPath} elements, to draw such contours.
Batch use of D3.js typically relies on a headless browser or a DOM-emulation library such as jsdom (\url{https://github.com/jsdom/jsdom}).
Matplotlib and D3.js can be used in situ within Python and JavaScript simulations, respectively.

\begin{table}[ht]
\centering
\setlength{\tabcolsep}{3pt}
\caption{Comparison of \texttt{slisvg} with representative visualization tools.
$\checkmark$: supported, $\triangle$: partially supported or requires additional effort (see text), $\times$: not supported.}
\begin{tabular}{@{}l|cccccc@{}}
\toprule
Tool & \begin{tabular}{c}Callable\\directly\\from\\Fortran\end{tabular}
& \begin{tabular}{c}Structured\\SVG\\output\end{tabular}
& \begin{tabular}{c}Non-rectangular\\domain\end{tabular}
& \begin{tabular}{c}Animated\\vectors\\in SVG\end{tabular}
& \begin{tabular}{c}Batch\\use\end{tabular}
& \begin{tabular}{c}in situ\\use\end{tabular} \\
\midrule
\texttt{slisvg}  & $\checkmark$ & $\checkmark$ & $\checkmark$ & $\checkmark$ & $\checkmark$ & $\checkmark$ \\
ParaView/VisIt   & $\triangle$  & $\times$     & $\checkmark$ & $\times$     & $\checkmark$ & $\checkmark$ \\
Matplotlib       & $\triangle$  & $\triangle$  & $\checkmark$ & $\times$     & $\checkmark$ & $\checkmark$ \\
gnuplot          & $\triangle$  & $\triangle$  & $\triangle$  & $\times$     & $\checkmark$ & $\triangle$ \\
PLplot           & $\checkmark$  & $\triangle$  & $\triangle$  & $\times$     & $\checkmark$ & $\checkmark$ \\
D3.js            & $\times$     & $\checkmark$ & $\triangle$  & $\checkmark$ & $\triangle$  & $\checkmark$   \\
\bottomrule
\end{tabular}
\label{tab:comparison}
\end{table}

The contribution of \texttt{slisvg} is to bridge this gap.
It provides a Fortran library that directly converts scalar and vector fields on two-dimensional slices into structured SVG elements, including filled contour paths, non-rectangular boundary paths, reusable arrow glyphs, and animated arrow glyphs.
Together with the browser-based viewer described in Section~\ref{sec:viewer}, it offers a simple workflow for generating, storing, and browsing many SVG slice images without relying on a full-scale visualization application.

\section{Implementation of \texttt{slisvg}}\label{sec:implementation}
We developed \texttt{slisvg} as a lightweight library for visualizing two-dimensional slice data extracted from three-dimensional numerical simulations.
In this paper, we use the term ``lightweight'' for the library primarily to mean that it has minimal software dependencies and can be integrated into a Fortran simulation or post-processing code with little additional effort.
Its runtime overhead, output file size, and memory usage are evaluated quantitatively in Section~\ref{sec:performance}.
We do not use the term to refer specifically to the size of the library source code or executable.
The library receives scalar or vector fields defined on a structured grid and writes the corresponding visualization directly as SVG elements.
The currently implemented functions include filled contours of scalar fields, contours on non-rectangular domains, arrow glyphs for vector fields, and animated arrow glyphs.

The library is written in eFortran, a dialect of Fortran~2008~\citep{Hosoyamada2018-wj}.
The source code is publicly available at \url{https://github.com/akageyama/slisvg/}.
The repository also includes \texttt{efpp.py}, a Python-based converter from eFortran source files to standard Fortran~2008 source files.
However, users do not need to understand eFortran or manually execute \texttt{efpp.py}.
The Makefile in the repository can be used to convert the source code and build the library.
In particular, \texttt{efpp.py} uses only the Python standard library.
Users can then call \texttt{slisvg} functions in Fortran code linked with the library, just as they call Matplotlib functions in Python code (see also Section~\ref{sec:performance}).
Therefore, direct integration with Fortran simulation codes is simple. 

The following subsections describe the main visualization methods implemented in \texttt{slisvg}.
We focus on how the visualization objects are represented as structured SVG elements rather than as raster images.

\subsection{Contours}

Contour plotting is a basic method for visualizing a two-dimensional scalar field.
In the standard marching squares algorithm~\citep{Telea2014-eu}, each square cell is examined independently to determine the local contour segments passing through that cell.
In \texttt{slisvg}, we instead use a contour-tracing algorithm designed for direct SVG path generation.
Starting from an intersection point between a contour line and a grid-cell edge, the algorithm traces the contour in a fixed direction until it returns to the starting point or reaches the boundary of the data domain.
For a given contour level, each grid point is classified as positive if its scalar value is greater than or equal to the contour level and as negative otherwise.
A contour intersection is defined only on an edge whose two endpoints have opposite classifications, and its position is determined by linear interpolation of the scalar values at the endpoints.
Thus, if one endpoint has a value exactly equal to the contour level and the other has a lower value, the intersection coincides with the former grid point.
If both endpoint values are equal to the contour level, both endpoints are classified as positive and the edge itself is not treated as a contour segment.
This convention provides a deterministic treatment of contours passing exactly through grid points or along grid-cell edges without introducing an additional numerical tolerance.

After a contour has been traced, its used intersection edges are marked so that they are not selected again.
The algorithm then searches for another unused starting edge and repeats the tracing procedure.
Consequently, disconnected contour components, including locally isolated contours surrounding extrema, are traced separately.

This tracing-based construction is well suited to SVG output because each traced contour is obtained directly as an ordered sequence of points.
The sequence is then written as an SVG \texttt{path} element, preserving the contour as a geometric curve rather than as a set of colored pixels.
Consequently, line width, color, dash pattern, and filling can be controlled using standard SVG attributes.
When a contour forms a closed curve, the interior region can be filled directly using the SVG \texttt{fill} attribute.

A square cell can contain four intersections between its edges and a given contour level.
In the standard marching squares algorithm, such a case leads to an ambiguity in how the four intersection points should be paired.
In the tracing algorithm used in \texttt{slisvg}, this saddle ambiguity is resolved by a fixed priority rule for selecting the next intersection.
For each incoming direction, the algorithm examines the possible outgoing edges in a prescribed order, beginning with the edge on the right-hand side of the direction of propagation, and selects the first valid contour intersection.
This rule uniquely determines the continuation of the traced path and prevents crossing contour segments from being introduced inside the cell.

\begin{figure}[ht]
\centering
\includegraphics[width=0.5\linewidth]{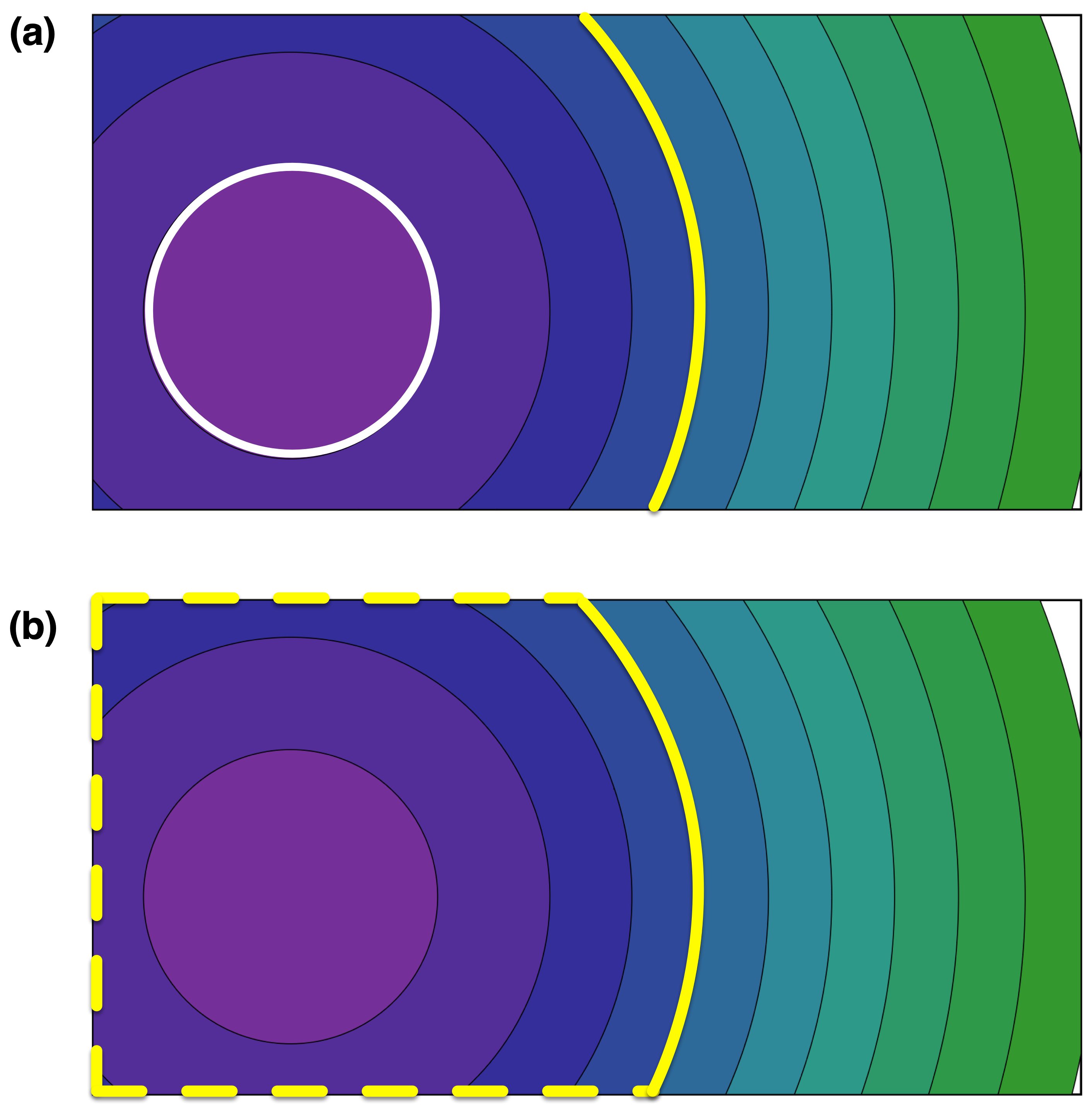}
\caption{
Contour visualization of a sample two-dimensional scalar field in SVG format.
The thin black curves represent contour lines, and the regions bounded by them are filled according to their contour levels.
(a) A closed contour, such as the white circular curve, can be filled directly using the SVG \texttt{fill} attribute.
An open contour, such as the yellow curve crossing the boundary of the data domain, cannot be filled by itself.
(b) By adding boundary segments, the open contour is converted into a pseudo-closed path that can be filled using the same SVG mechanism
}
\label{240311112227}
\end{figure}

Figure~\ref{240311112227} illustrates how filled contours are represented in SVG.
A closed contour, such as the white circular curve in Fig.~\ref{240311112227}(a), can be filled directly because the corresponding SVG path encloses a region.
By contrast, a contour that intersects the boundary of the data domain remains open and cannot be filled by itself.
To handle such cases, \texttt{slisvg} adds boundary segments to the open contour and forms a pseudo-closed path, as shown in Fig.~\ref{240311112227}(b).
The pseudo-closed path is constructed as follows.
The contour tracer first follows a contour segment until the segment reaches the boundary of the valid data region.
Because this contour segment is open, it cannot by itself define a region to be filled.
The tracer therefore switches from contour tracing to boundary tracing at the contour--boundary intersection.
It then follows the ordered boundary points in a fixed direction until it reaches another contour--boundary intersection.
The traced boundary segment is appended to the open contour segment, thereby forming a closed SVG path.
The resulting path can then be filled using the standard SVG \texttt{fill} attribute.

\begin{algorithm}[t]
\caption{Pseudo-closed path construction for a contour level $c$}
\label{alg:pseudo-closed}
\begin{algorithmic}[1]
\Require Scalar field $f$, grid mask $\mathcal{M}$, contour level $c$
\Ensure Closed SVG sub-paths representing regions with $f \ge c$
\State Construct the ordered boundary grid points
       $B=(b_1,\ldots,b_{N_B})$ from $\mathcal{M}$ in counter-clockwise order
\State Classify each valid grid point as $P$ if $f\ge c$ and as $M$ otherwise
\State Compute contour intersections on $PM$ and $MP$ grid edges
\While{an unused starting edge exists}
  \State Select a starting edge and initialize $\mathit{path}$
  \State Set the tracing mode to either interior or boundary tracing
  \Repeat
    \If{the tracer is in the interior}
      \State Follow the contour to the next intersection using the prescribed priority rule
      \State Append the intersection point to $\mathit{path}$
      \If{the intersection lies on a boundary edge}
        \State Switch to boundary tracing
      \EndIf
    \Else \Comment{boundary tracing for pseudo-closing}
      \State $e \gets$ next boundary edge along $B$
      \If{$e$ is a $PP$ edge}
        \State Append the next boundary grid point to $\mathit{path}$
      \ElsIf{$e$ is a $PM$ edge}
        \State Append the interpolated contour intersection on $e$ to $\mathit{path}$
        \State Switch to interior tracing
      \EndIf
    \EndIf
    \State Mark the traversed edge as used
  \Until{the tracer returns to the starting edge}
  \State Output $\mathit{path}$ as a closed SVG sub-path
\EndWhile
\end{algorithmic}
\end{algorithm}

\begin{figure}[ht]
\centering
\includegraphics[width=\linewidth]{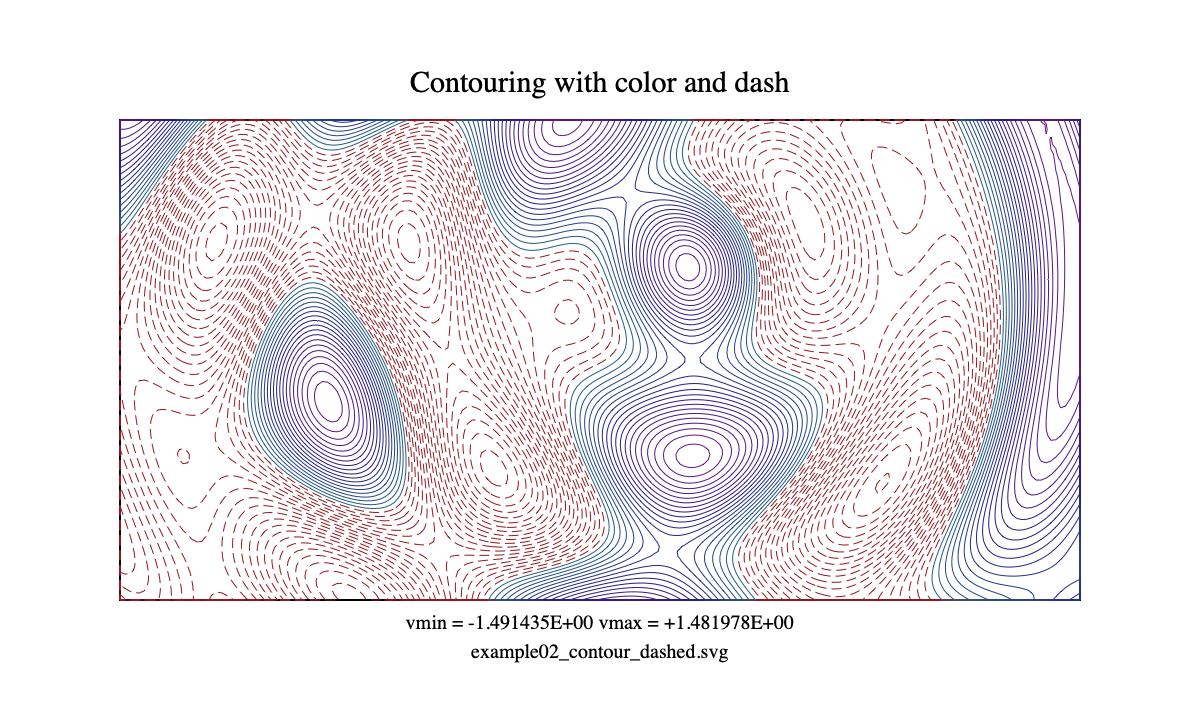}
\caption{
Dashed contour visualization of a sample two-dimensional scalar field in SVG format.
Positive and negative scalar values are shown by bluish solid curves and red dashed curves, respectively
}
\label{240313104929}
\end{figure}

SVG also provides a simple mechanism for dashed contours.
The dash and gap lengths can be specified by the \texttt{stroke-dasharray} attribute of the path.
Figure~\ref{240313104929} shows an example in which positive and negative contour levels are distinguished by solid and dashed curves.

\subsection{Contours on non-rectangular domains}

Many slice domains in numerical simulations are not rectangular.
For example, a Cartesian grid may be used to represent a cross-section of a body with an oblique or curved boundary.
In such cases, contour paths may intersect the boundary of the valid data region.
The pseudo-closed path construction described above is therefore useful for filling contour regions on non-rectangular domains.

In \texttt{slisvg}, the valid data region is specified by a grid-point mask that classifies each grid point as inside the domain, on its boundary, or outside the domain.
Contour tracing ignores an edge if either of its endpoints is classified as outside the domain.
The boundary points, on the other hand, are connected in their prescribed order to define the boundary path of the valid region.
Thus, masked regions are excluded from contour tracing while contour lines can terminate at the boundary of the valid region.
The routine by which a tracer moves along the boundary, used in the pseudo-closed path construction in a rectangular domain, is also valid for a diagonal boundary without modification.
Because the boundary is represented as an ordered sequence of grid points, the same boundary-tracing procedure applies to rectangular, diagonal, and other grid-conforming boundaries without changing the pseudo-closed-path algorithm.
The detected boundary segments are then used as parts of SVG paths when open contour segments must be closed for filling.
This approach allows the same SVG \texttt{fill} mechanism to be used for both rectangular and non-rectangular slice domains.

\begin{figure}[ht]
\centering
\includegraphics[width=0.6\linewidth]{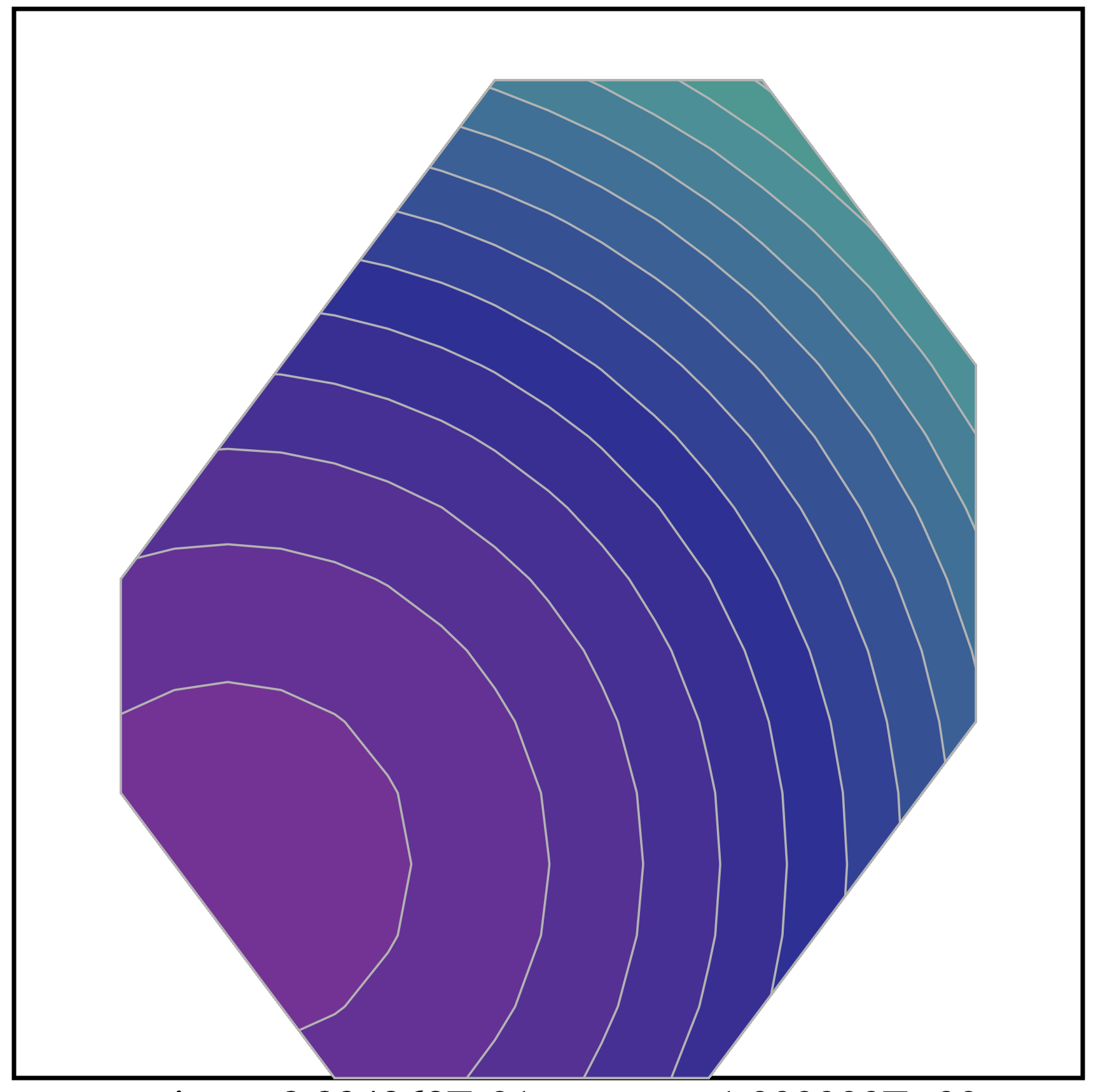}
\caption{
Contour visualization of a sample two-dimensional scalar field defined on a non-rectangular domain.
The solid gray curves represent contour lines, and the filled regions are constructed using pseudo-closed paths that include boundary segments
}
\label{240328143147}
\end{figure}

Figure~\ref{240328143147} shows an example in which the scalar field is defined inside a region bounded by diagonal boundaries.
The contour lines and boundary segments are combined into fillable SVG paths, so that filled contour visualization can be applied without first converting the non-rectangular domain into a raster mask.

\subsection{Arrow glyphs}

Vector fields can be visualized by placing arrow glyphs at grid points.
A useful feature of SVG for this purpose is the ability to define a graphical object once and reuse it many times.
In SVG, an arrow glyph can be defined as a group, using the \texttt{g} element, and placed repeatedly using the \texttt{use} element.

\begin{figure}[ht]
\centering
\includegraphics[width=\linewidth]{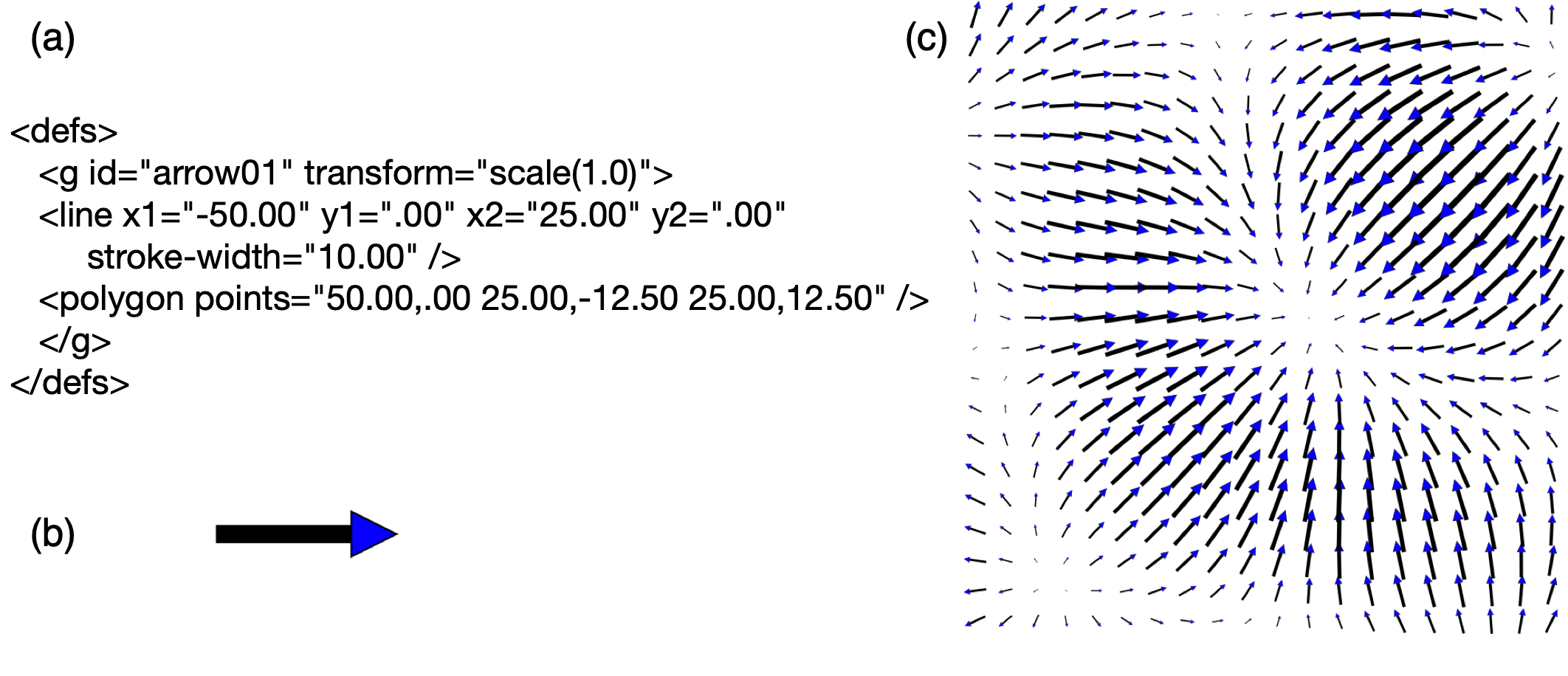}
\caption{
Arrow-glyph visualization of a sample vector field.
(a) SVG code defining an arrow glyph as a grouped object.
(b) The arrow glyph defined by the code in (a).
(c) Vector-field visualization obtained by reusing the same glyph with different positions, orientations, and scales
}
\label{240313113105}
\end{figure}

Figure~\ref{240313113105} shows the basic idea.
A single arrow glyph is defined as a reusable object.
For each grid point, \texttt{slisvg} writes a \texttt{use} element with a transformation that specifies the position, rotation angle, and scale of the glyph.
The rotation angle represents the vector direction, and the scale represents the vector magnitude.
This avoids writing the full arrow geometry for every grid point and keeps the SVG structure compact and editable.

\begin{figure}[ht]
\centering
\includegraphics[width=\linewidth]{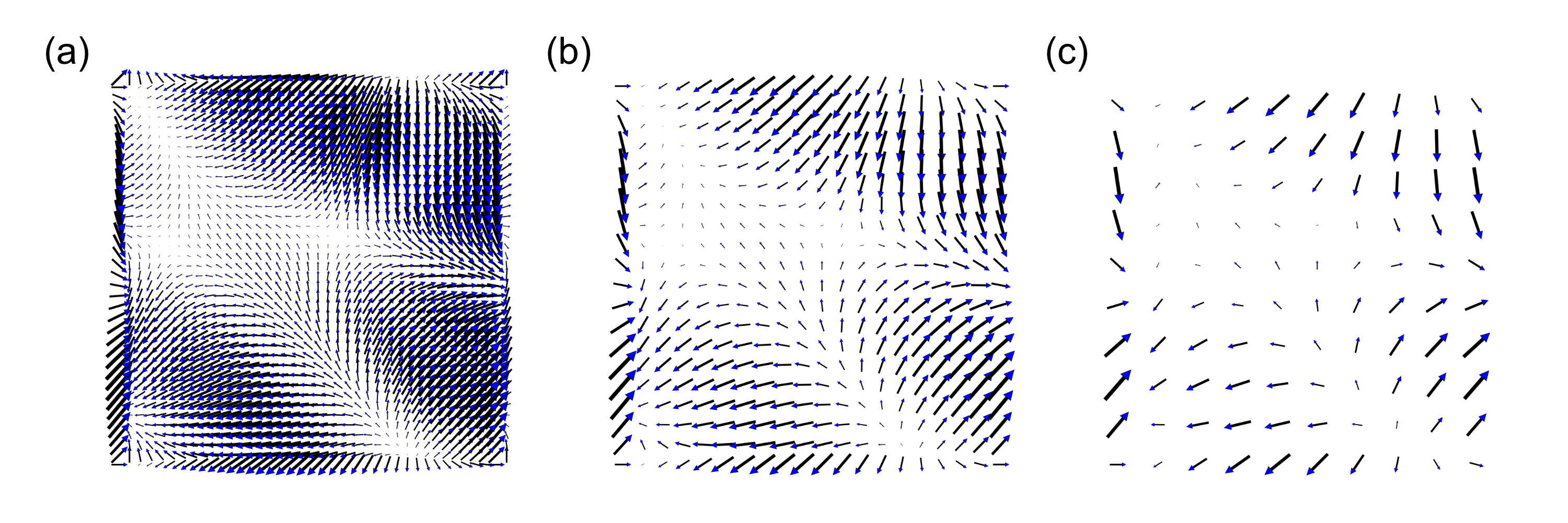}
\caption{
Decrease in the density of displayed arrow glyphs for an SVG file visualizing a sample vector field.
(a) The original SVG.
(b, c) SVGs obtained by thinning out the displayed arrow glyphs in (a). These are displayed without regenerating the SVG files, just by editing the \texttt{visibility} attribute
}
\label{260930175723}
\end{figure}

Multiple arrow glyphs are also grouped in \texttt{slisvg}. 
The library groups arrow glyphs at regular intervals and identifies each group using the \texttt{id} attribute.
When the \texttt{visibility} attribute of the corresponding \texttt{g} element is set to `\texttt{hidden}', all glyphs belonging to the group disappear from the screen. 
Using this feature, users can easily reduce the density of displayed glyphs by editing the attribute manually or via JavaScript, even after the SVG files have been generated. 
Figure~\ref{260930175723} shows that arrow glyphs are thinned out by editing an SVG file.

\subsection{Animated arrow glyphs}

SVG can also describe simple animations.
There are two common approaches to animation in SVG: CSS (Cascading Style Sheets)-based animation and native SVG animation based on SMIL (Synchronized Multimedia Integration Language)~\citep{Drasner2017-qj}.
In \texttt{slisvg}, we adopt the SMIL-based approach because the animation can be embedded directly in the SVG file.
The generated file can therefore be viewed as a self-contained animated SVG image.
According to current browser-support data (\url{https://caniuse.com/svg-smil}), SVG SMIL animation is supported by major modern desktop and mobile browsers, but not by Opera Mini.

The animated arrow glyph has the same basic structure as the static arrow glyph, but the arrowhead is moved repeatedly along the shaft.
This motion indicates the direction of the vector.
When the whole glyph is scaled according to the vector magnitude, the travel distance of the arrowhead is also scaled.
If the animation duration is kept constant, the speed of the arrowhead becomes proportional to the vector magnitude.
This redundant encoding of vector magnitude by both glyph scale and arrowhead speed is intentional and can help users gain a more intuitive understanding of vector fields.
However, for dense vector fields or fields with a large dynamic range, large differences in glyph size and animation speed may reduce readability.
In such cases, users can reduce the displayed glyph density as described in Section 3.3 or disable the animation when it is not needed.

\begin{figure}[ht]
\centering
\includegraphics[width=\linewidth]{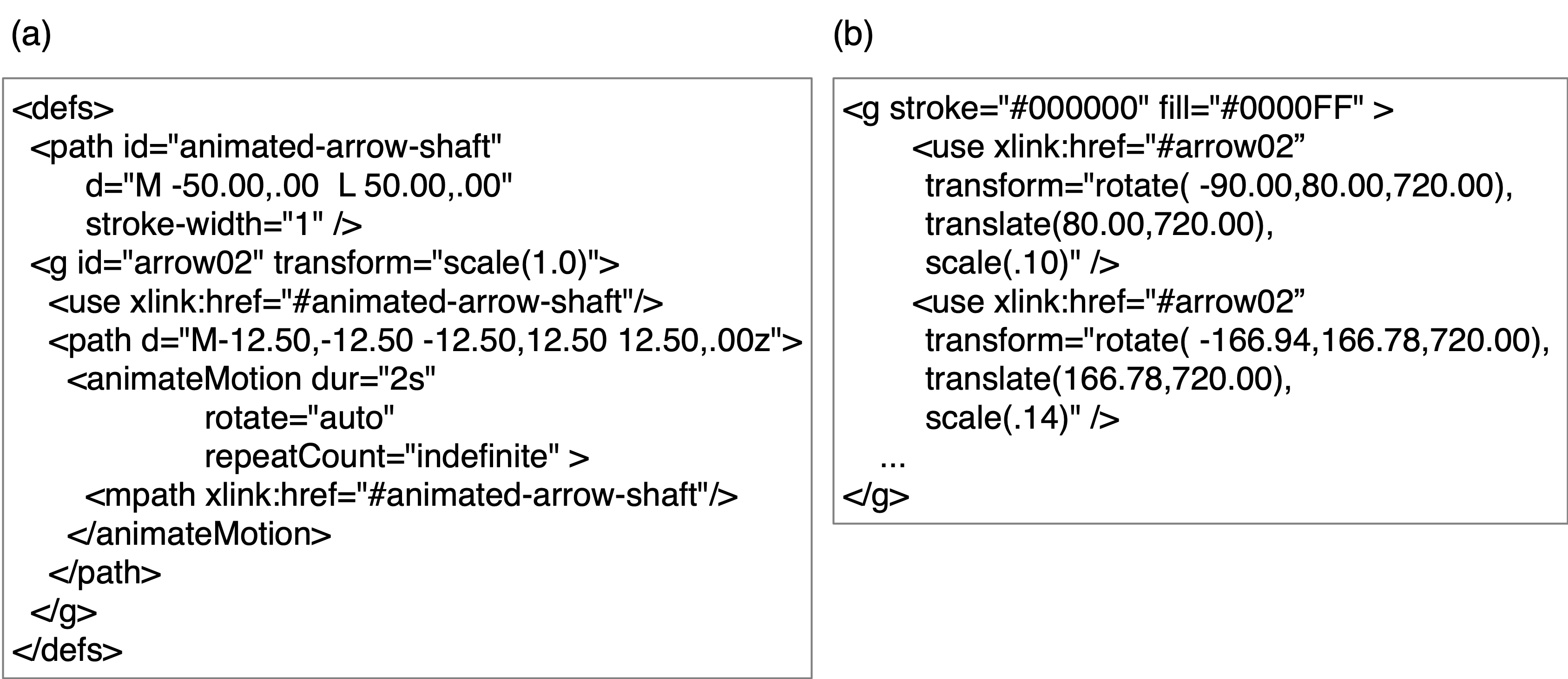}
\caption{
SVG representation of an animated arrow glyph.
(a) Definition of the grouped animated glyph \texttt{arrow02}.
(b) Use of the glyph with translation, rotation, and scaling to represent a vector at a grid point
}
\label{240321145221}
\end{figure}

Figure~\ref{240321145221} shows an example of the SVG code for an animated arrow glyph and its use.
The glyph is first defined as a group.
It is then reused at grid points with transformations determined from the local vector values.

\begin{figure}[ht]
\centering
\includegraphics[width=0.7\linewidth]{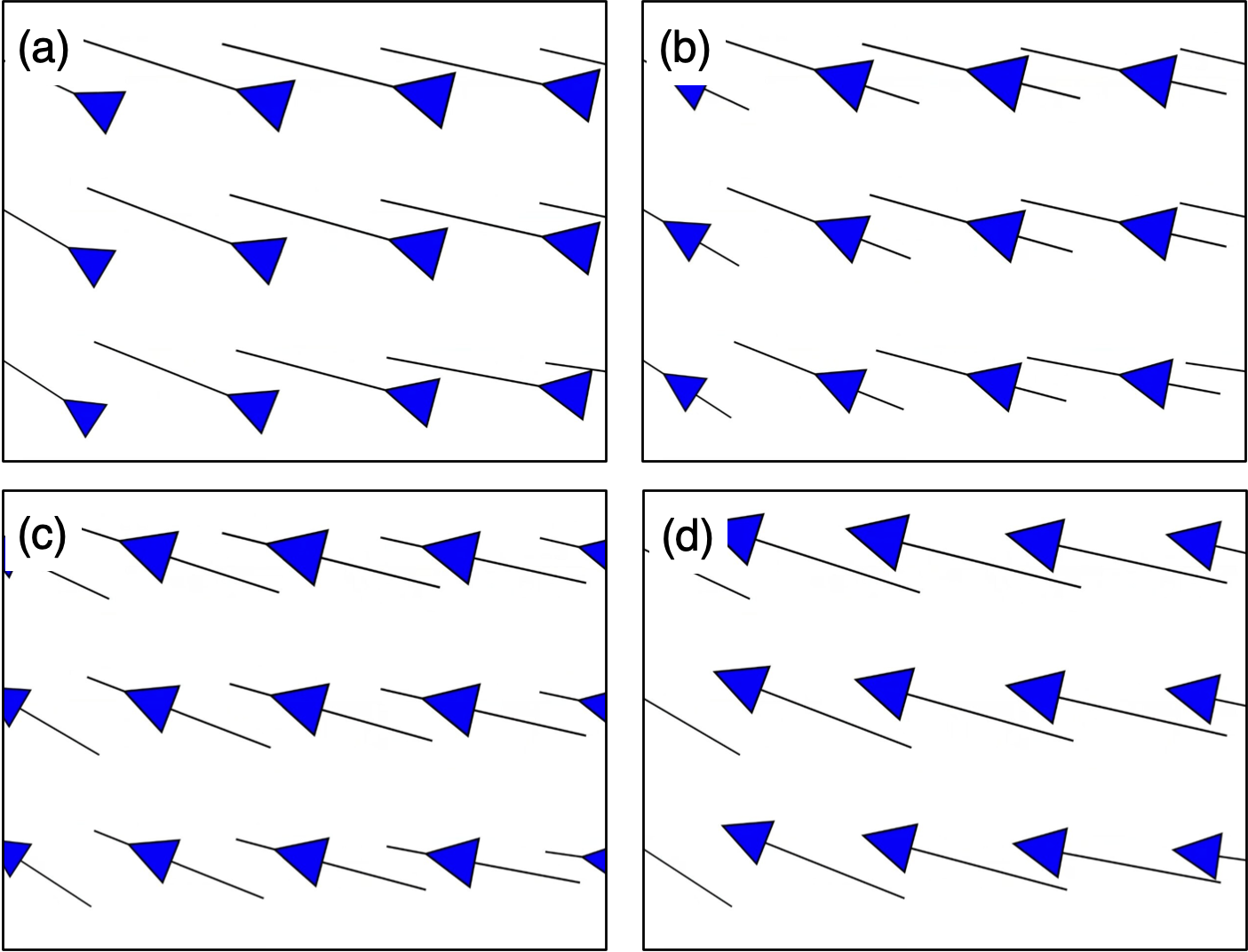}
\caption{
Animated arrow visualization of a sample two-dimensional vector field.
Panels (a)--(d) show successive phases of the arrowhead motion
}
\label{240328144432}
\end{figure}

Figure~\ref{240328144432} shows a sample animated-arrow visualization.
Although the printed figure shows only several phases of the motion, the SVG file itself contains the animation.
This representation allows vector direction and relative magnitude to be conveyed within a single browser-viewable file.

\section{Browser viewer for \texttt{slisvg}}\label{sec:viewer}

We have developed a lightweight viewer for displaying SVG images generated by \texttt{slisvg}.
For the viewer, ``lightweight'' refers to the fact that it runs as a single web page in a standard browser and requires no installation of a dedicated visualization application.
The viewer is implemented as a single web page consisting of HTML (HyperText Markup Language), CSS, and JavaScript, and requires no installation of dedicated software to run in a standard web browser.

The viewer works on major modern browsers that support the File and Directory Entries API used for folder traversal; we tested it with animated SVG files generated by \texttt{slisvg} using Google Chrome 158.0.8127.108 and Mozilla Firefox 162.0 on both macOS and 64-bit Windows, Safari 27.2 on macOS, and Microsoft Edge 158.0.4370.61 on 64-bit Windows.
It is publicly available online\footnote{\url{https://slisvg-viewer.vercel.app/}}, allowing researchers to access it from any device whose web browser supports folder drag and drop, such as desktop and laptop computers.

The viewer consists of two primary components: a user interface layer and a control logic layer. 
When handling three-dimensional simulation data, it is often necessary to visualize multiple cross-sections and track the temporal evolution of the data for multiple variables. 
To meet these requirements, the user interface layer provides a drop area for folder input, an image display area, a dropdown menu for selecting the variable to display, two independent sliders for switching cross-sections and time steps, and play/stop buttons for time-series playback.
A displayed SVG file is directly embedded as an \texttt{svg} element in a shadow DOM attached to the image display area, after sanitization.
The control logic layer, implemented in JavaScript, handles file loading, filename parsing, data structuring, and display updates in response to user interactions.

Loading a large collection of SVG files efficiently is a central challenge of the viewer implementation. 
When a user drops a folder onto the drop area, the viewer uses the \texttt{webkitGetAsEntry()} method of the File and Directory Entries API to traverse the folder contents and identify SVG files.
Since the browser's \texttt{readEntries()} method returns at most 100 entries per call, the viewer invokes it recursively until all entries in the folder have been retrieved.
Each SVG file is then converted to an object URL using the \texttt{URL.createObjectURL()} method.
The filename must include a slice index, a variable name, and a time step, encoded as \texttt{slice\_<N>}, an arbitrary variable-name string, and \texttt{s=<N>}, respectively.
These values are extracted automatically using the regular expression \texttt{\_slice\_({\textbackslash}d+)\_(.+?)\_s=({\textbackslash}d+)}, and any file whose name does not match this pattern is ignored. 
The extracted slice index, variable name, and step number are used as keys in a nested associative array that stores the corresponding object URLs, organized as variable × slice × time.
When a folder is dropped, a dropdown menu listing the variables existing in the folder is displayed, allowing the user to select which variable to view; the slice and time controls are then populated based on the files available for the selected variable.
The time axis is constructed from the union of time steps existing across all slices, even when the number of time steps differs between slices.
If a selected slice--time combination has no corresponding file, the viewer displays a ``No data for this combination'' message instead of retaining the previously displayed image.
The slice index allows the user to switch between cross-sections, while the step number allows them to observe the temporal evolution at a given cross-section. 
These two navigation controls operate independently of each other.
The filename pattern is currently fixed.
Supporting user-specified filename templates (e.g., \texttt{\{slice\}}, \texttt{\{var\}}, \texttt{\{s\}}) remains a natural extension for future work.

\begin{figure}[ht]   \centering   
  \includegraphics[width=\linewidth,height=0.8\textheight,keepaspectratio]{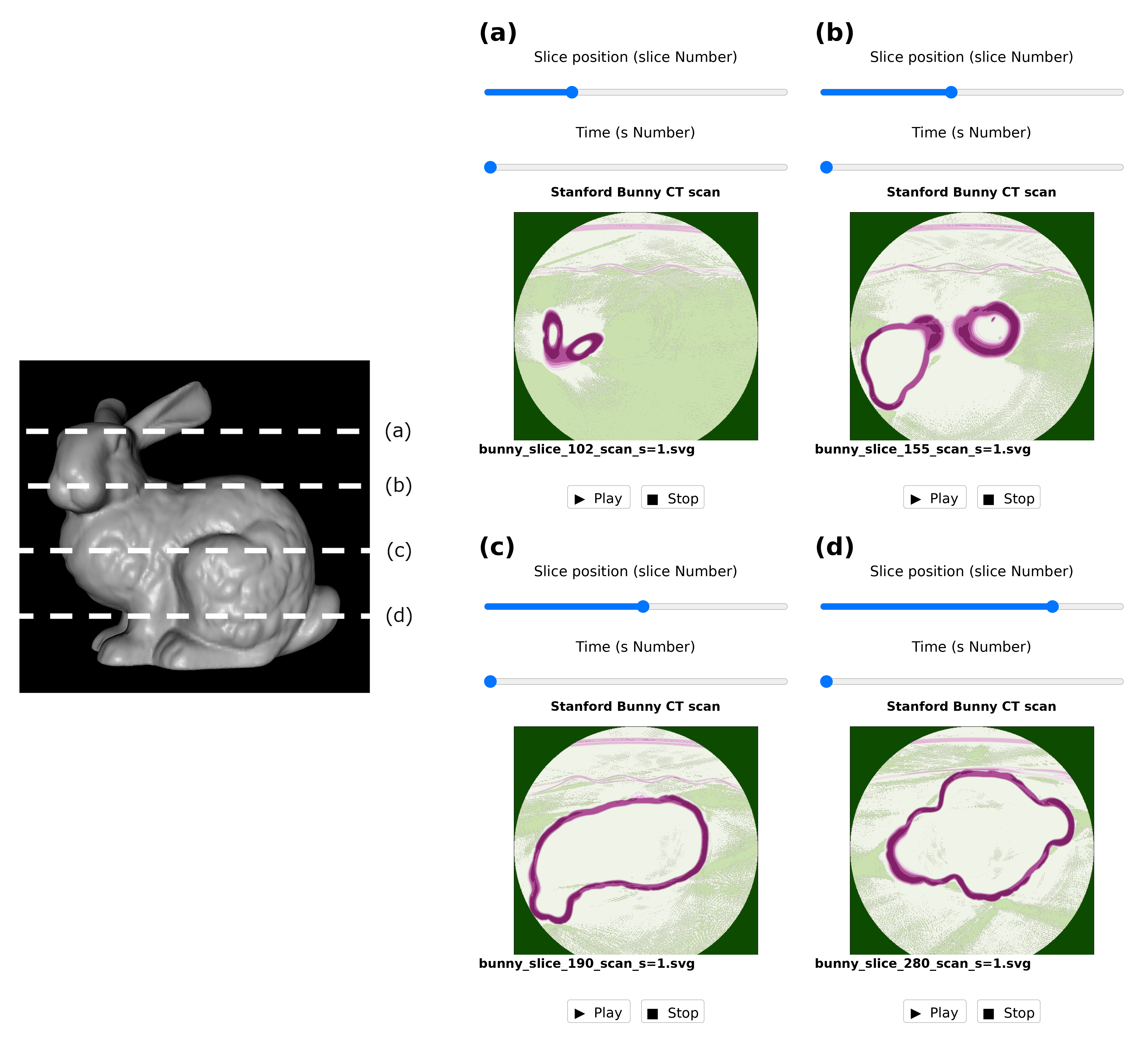}   
      \caption{
      Demonstration of the developed browser-based SVG viewer.
      The left panel shows the Stanford Bunny model~\citep{3Dbunny}.
      The Stanford Bunny model is courtesy of the Stanford University Computer Graphics Laboratory.
      The right panel shows cross-sectional SVG images of its scan data~\citep{StanfordBunnyCT} displayed in the viewer.
      Each subfigure in the right panel shows the cross-sectional image corresponding to the slice position indicated in the left panel
      }
      \label{viewer}
\end{figure}

Display control and time-series playback are realized through the two independent sliders and play/stop buttons.
Each time a slider is manipulated, the \texttt{svg} element embedded in the image display area is updated by referencing the corresponding object URL in the associative array.
This allows images to be switched without reloading the page.
In addition, the viewer caches recently used SVG trees to avoid reparsing them; the cache limit is set to 100 entries in the current implementation.
Since the slice and time sliders operate independently, the user can observe temporal changes while holding a fixed slice position, or compare different slice positions at a specific time step.
Figure~\ref{viewer} shows an example of switching images across different slice positions.
When the play button is pressed, the \texttt{setInterval()} method automatically advances the time slider at a fixed interval.
Once the time slider reaches the maximum value, playback loops back to the beginning.
This playback feature enables the temporal evolution at a given slice position to be observed as an animation without converting the static SVG images into a video file.

\section{Performance of \texttt{slisvg} and its viewer}\label{sec:performance}

\begin{figure}[ht]
\centering
\includegraphics[width=\linewidth]{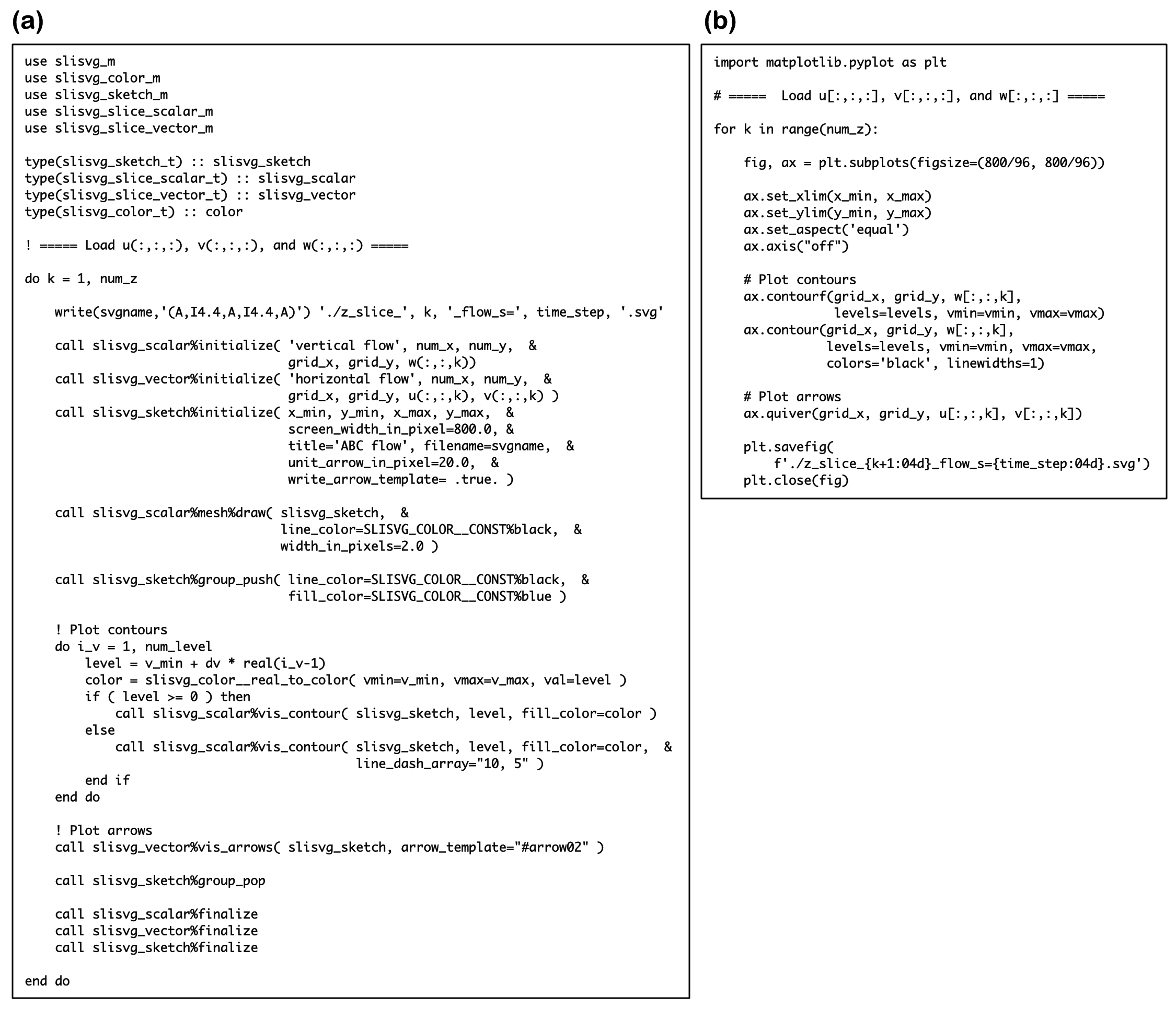}
\caption{
Code snippets for quantitative evaluation of performance.
(a) Sample Fortran code snippet using \texttt{slisvg}.
(b) Python code snippet corresponding to (a). This code uses Matplotlib as a visualization library.
The \texttt{figsize} optional parameter is set to $(800/96, 800/96)$ so that the \texttt{width} and \texttt{height} of the SVG become $600\,\mathrm{pt}$, which is equivalent to $800\,\mathrm{px}$ in SVG
}
\label{260930181112}
\end{figure}

This section demonstrates the performance of \texttt{slisvg} and the browser viewer introduced in Section~\ref{sec:viewer}. 
We choose an exponentially decaying ABC flow~\citep[e.g.,][]{Moffatt_2021} as the time-dependent three-dimensional sample vector field $(u(x,y,z,t), v(x,y,z,t), w(x,y,z,t))$.
Figure~\ref{260930181112}(a) shows a Fortran code snippet that calls \texttt{slisvg} functions and visualizes this sample field.
Here, the vertical flow $w$ is represented as contour lines, and the horizontal flow $(u,v)$ as animated arrow glyphs.
We use Matplotlib~\citep{Hunter2007-nz} for quantitative comparison of performance, and the corresponding Python code snippet is shown in Figure~\ref{260930181112}(b).
Note that, for Matplotlib, arrow glyphs are static.
We conducted this comparative experiment on a MacBook Air with an Apple M4 chip (10-core CPU) and 24 GB of memory under macOS 27.2.1. 
Our software environment consisted of GNU Fortran 16.2.0 and Python 3.12.14 (NumPy 2.5.3 and Matplotlib 3.11.2).
All the measurements were performed three times, and we display their average values below.

\begin{figure}[ht]
\centering
\includegraphics[width=\linewidth]{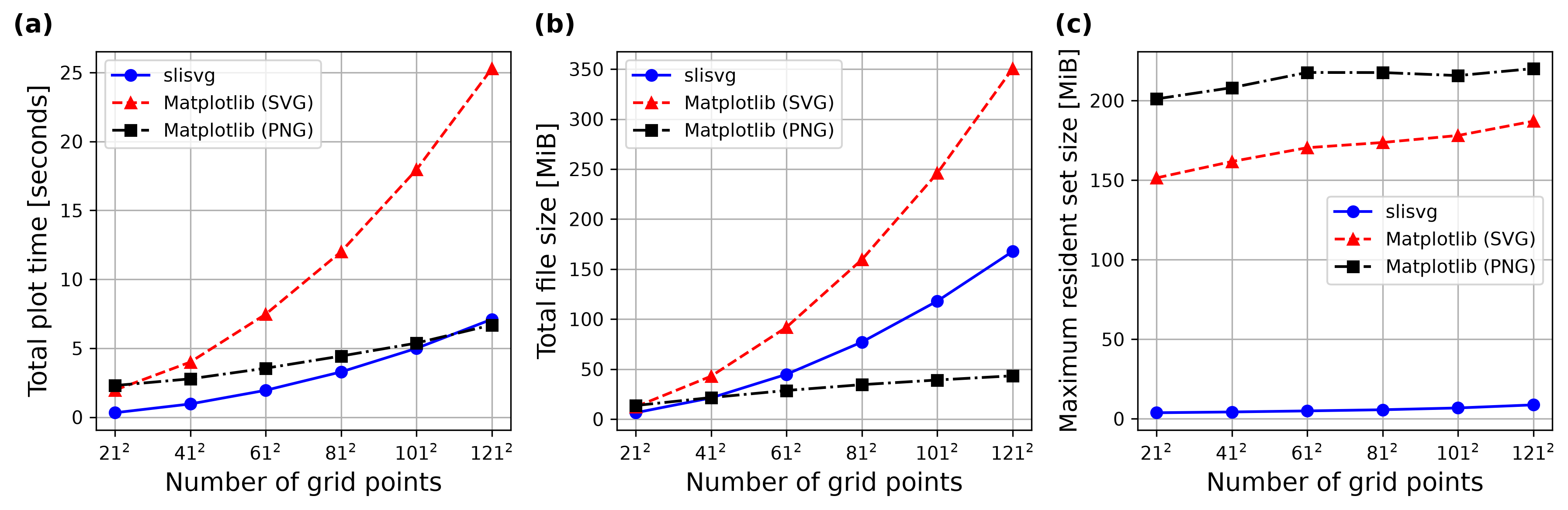}
\caption{
Performance evaluation of (a) total plot time in seconds, (b) total file size in mebibytes, and (c) maximum resident set size in mebibytes.
The horizontal axis of each panel represents the number of grid points in a slice.
The blue circles with solid lines, the red triangles with dashed lines, and the black squares with dash-dotted lines represent the cases in which \texttt{slisvg} generates SVG files, Matplotlib generates SVG files, and Matplotlib generates PNG files, respectively
}
\label{261030150559}
\end{figure}

Figure~\ref{261030150559} compares the performance of \texttt{slisvg} with that of Matplotlib in terms of plot time, file size, and memory usage. 
In this comparison, we fixed the number of time steps at $10$, and the number of slices in the $z$ direction at $10$.
Since both time step and slice are swept by loops inside the codes, $100$ SVG images are generated in total by each code.
We changed the number of grid points in both the $x$ and $y$ directions to $21$, $41$, $61$, $81$, $101$, and $121$.
The number of contour levels is set to $10$, and (animated) arrow glyphs are placed at all the grid points.
Thus, increasing the grid resolution simultaneously increases the number of arrow glyphs, allowing the scaling with glyph count to be evaluated in the same experiment.
Figure~\ref{261030150559}(a) shows the total plot time against the number of grid points.
For the Fortran code with \texttt{slisvg}, we used the \texttt{system\_clock} function to measure the execution time of its visualization part, while the \texttt{time.perf\_counter()} function was utilized in the Python code with Matplotlib.
The comparative results for the total file size, which was measured using the Bash \texttt{stat} command, are shown in Figure~\ref{261030150559}(b).
Figure~\ref{261030150559}(c) depicts the maximum resident set size as a function of the number of grid points.
We measured these values by using the \texttt{/usr/bin/time} command with the \texttt{-l} option.
These results show that \texttt{slisvg} has shorter plot times, smaller file sizes, and lower memory usage than Matplotlib for the tested cases.
In particular, the results for file size indicate that the structured SVG generated by \texttt{slisvg} achieves smaller file sizes owing to its non-redundant representation.

\begin{figure}[ht]
\centering
\includegraphics[width=\linewidth]{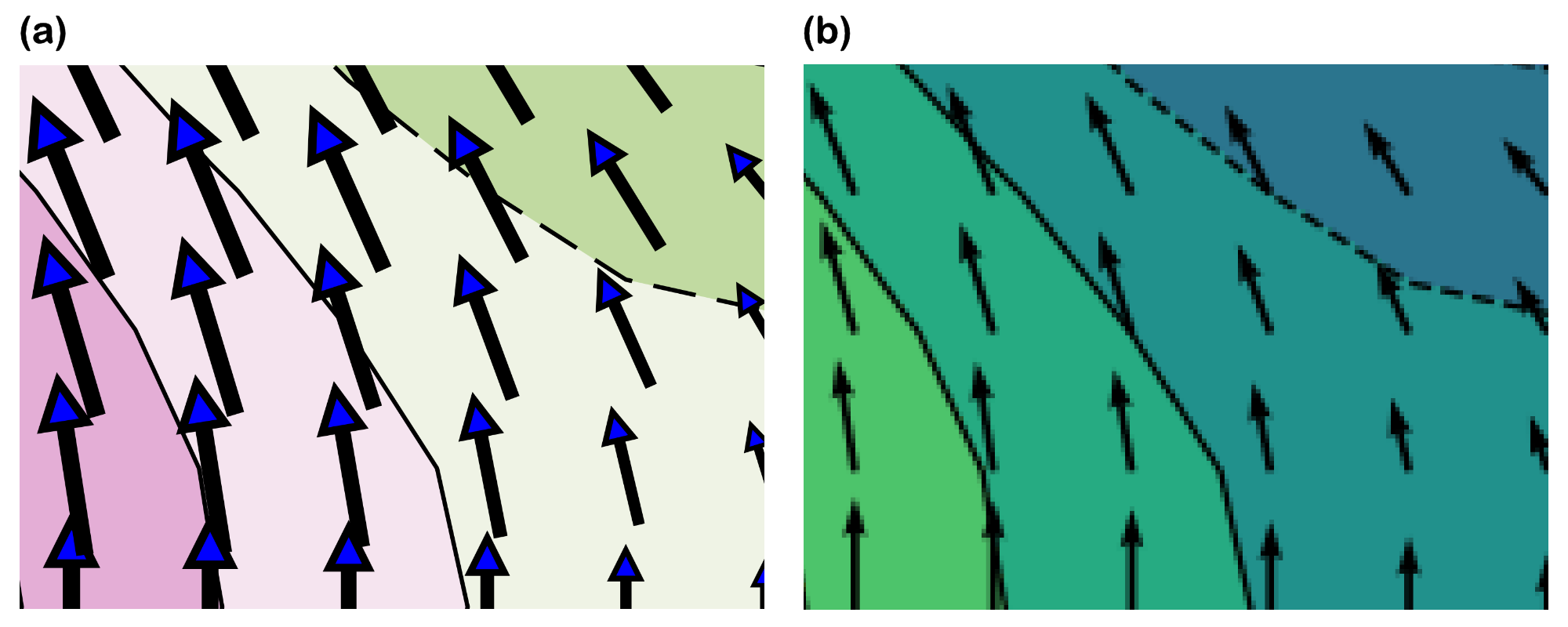}
\caption{
Screenshots at higher magnification.
The number of grid points in the slice is set to $21^2$.
(a) Screenshot for an SVG image generated by \texttt{slisvg}. The file size of the original SVG file is $68.9\,\mathrm{KiB}$.
(b) Screenshot for a PNG image generated by Matplotlib. The file size of the original PNG file is $163.4\,\mathrm{KiB}$
}
\label{261004175607}
\end{figure}

We also make a comparison with PNG files generated by Matplotlib.
To unify the pixel size, the \texttt{dpi} is set to 96 in the Python code, so that generated PNG images have $800\,\mathrm{px}\times800\,\mathrm{px}$.
These results are represented as the black squares with dash-dotted lines in Figure~\ref{261030150559}.
We recognize, for the tested cases, that \texttt{slisvg} achieves shorter or comparable plot times and lower memory usage than in the case where Matplotlib generates PNG files.
However, in the test with the highest grid resolution ($121^2$ points), the total plot times are reversed, with the plot time of \texttt{slisvg} ($\approx 7.10\,\mathrm{s}$) being longer than that when Matplotlib generates PNG files ($\approx 6.69\,\mathrm{s}$).
Moreover, the total file size of the PNG files generated by Matplotlib becomes smaller than that of the SVG files generated by \texttt{slisvg} as the number of grid points increases.
This is because the PNG images have a fixed pixel size, regardless of the number of grid points.
Thus, PNG files tend to lose visual quality and information about the simulation results more than SVG files.
Figure~\ref{261004175607} shows screenshots at higher magnification for an SVG image generated by \texttt{slisvg} and the corresponding PNG file generated by Matplotlib. 
The screenshot for the PNG file looks pixelated, and its visual quality deteriorates somewhat.

\begin{figure}[ht]
\centering
\includegraphics[width=\linewidth]{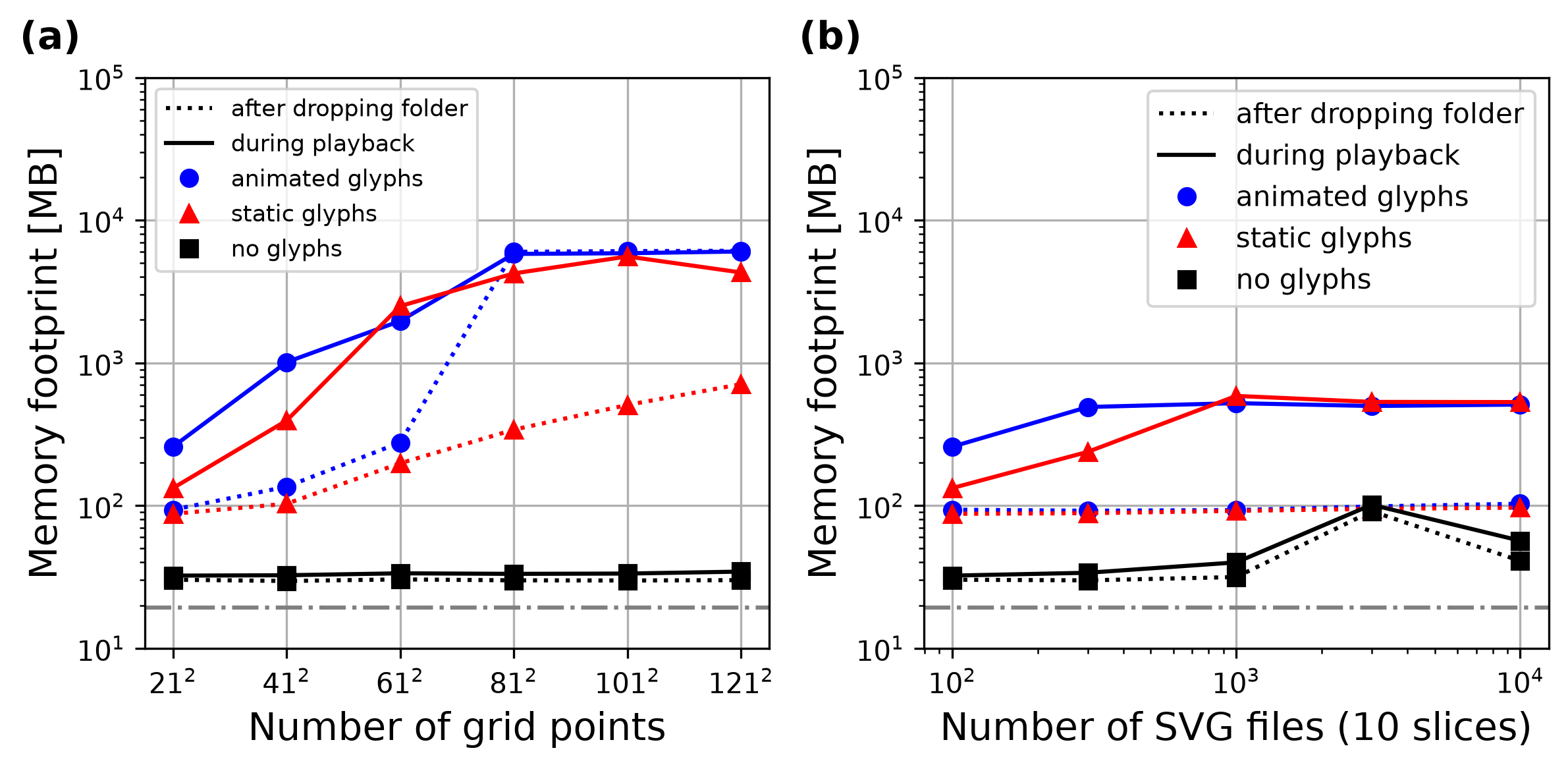}
\caption{
Memory footprint in megabytes as a function of the number of (a) grid points and (b) SVG files. 
The dotted lines represent the measured value for the memory usage when no operations were performed after a user dropped a folder containing SVG files into the drop area of the viewer.
The solid lines represent the measured value during the playback mode.
The blue circles, red triangles, and black squares correspond to the case where animated arrow glyphs, static arrow glyphs, and only contours are written in SVG files, respectively.
We generated SVG files with static arrows by replacing \texttt{\#arrow02} with \texttt{\#arrow01} within the code snippet of Fig.~\ref{260930181112}(a).
The gray horizontal dash-dotted line corresponds to the baseline memory usage ($\approx 19.4\,\mathrm{MB}$) before a user drops a folder into the drop area. 
For (b), the number of grid points in a slice is set to $21^2$. 
Note that the playback mode automatically switches only among the SVG files of the selected slice ($1/10$ of the horizontal-axis values in (b))
}
\label{261004194434}
\end{figure}

Figure~\ref{261004194434} shows the performance of the browser viewer. 
We conducted the measurements on the same MacBook Air using Google Chrome 158.0.8127.108 with its task manager.
For all the measurements, the browser's viewport and zoom were fixed so that the entire viewer was always displayed on the laptop's screen.
When the values displayed in the task manager became sufficiently steady, we adopted them as valid measured values.
In addition, each experiment was conducted after the viewer tab was terminated from the task manager, so that it was always started from a fresh process.
Figure~\ref{261004194434}(a) shows the memory footprint against the number of grid points in a slice.
Here, we measured the memory usage for two cases.
The first set was obtained when no operations were performed after a user dropped a folder having SVG files generated by \texttt{slisvg} into the drop area.
These measured values are represented as the dotted lines in the figure.
The second set corresponds to the measured values during the playback mode, and their values are represented as the solid lines there.
As the number of grid points increases, the memory usage grows since more animated arrow glyphs are displayed in the viewer.

Notably, the memory usage for higher grid resolutions than $61$ grid points per direction amounts to several gigabytes even before playback.
These measured values provide a guideline for suitable densities of the animated arrow glyphs written in SVG files.
A similar trend is observed for the case where static arrow glyphs are used during the playback mode (red triangles with solid lines).
On the other hand, the memory usage after dropping the folder that contains SVG files with static arrow glyphs shows a gradual increase with the number of grid points.
When only contours are written in SVG files (black squares in the figure), the dependence of the memory usage on the number of grid points is weak.
Therefore, huge memory usage at high grid resolutions is probably caused by numerous \texttt{use} elements of arrow glyphs and their animation rendering.
This aspect is a limitation of the current viewer and requires further improvement in the future.

Figure~\ref{261004194434}(b) shows the memory footprint as a function of the number of SVG files. 
In this plot, the number of slices remains fixed at $10$, and the number of time steps is changed to $10$, $30$, $100$, $300$, and $1000$, corresponding to $100$, $300$, $1000$, $3000$, and $10{,}000$ SVG files, respectively.

Even though the number of SVG files increased, the memory usage did not increase drastically.
Overall, the performance measurements show that the viewer can help two-dimensional slice visualization for long-time high-resolution simulations, which are accompanied by a large number of grid points and slice images, provided that the arrow glyphs are sufficiently sparse. 

\FloatBarrier

We also measured the viewer loading time using the same datasets and computational environment as in Fig.~\ref{261004194434}(b) with animated arrow glyphs.
Here, the loading time is defined as the elapsed time from dropping a folder onto the viewer until the first SVG image has been loaded.
Each measurement was performed three times, and Table~\ref{tab:viewer-loading} shows the average values.
The loading time increases with the number of files, from approximately $98\,\mathrm{ms}$ for 100 files to approximately $2.17\,\mathrm{s}$ for 10,000 files.
Thus, for the largest tested dataset containing 10,000 SVG files, the first image is loaded in approximately $2.17\,\mathrm{s}$.

\begin{table}[ht]
\centering
\caption{Viewer loading time as a function of the number of SVG files.
The loading time is defined as the elapsed time from dropping a folder onto the viewer until the first SVG image has been loaded.
Each value is the average of three measurements.}
\begin{tabular}{r|r}
\toprule
Number of SVG files & Loading time (ms) \\
\midrule
100    & 97.6   \\  
300    & 134.8  \\  
1000   & 259.0  \\  
3000   & 687.5  \\  
10000  & 2165.9 \\  
\bottomrule
\end{tabular}
\label{tab:viewer-loading}
\end{table}

\section{Summary}\label{sec:summary}

We presented \texttt{slisvg}, a Fortran library for directly generating SVG visualizations from two-dimensional slice data produced by numerical simulations.
The library represents visualization objects, such as contour paths, filled regions, and vector-arrow glyphs, as structured SVG elements rather than as rasterized images.
This approach preserves the quality of graphical elements under magnification and allows the generated files to be viewed in standard web browsers without dedicated visualization software.
Moreover, the library has minimal dependencies and little integration effort.

The current implementation supports filled contour visualization of scalar fields, including data defined on non-rectangular slice domains.
Open contour segments that intersect the boundary of the valid data region are combined with boundary segments to form pseudo-closed SVG paths, so that the standard SVG \texttt{fill} mechanism can be used.
The library also supports vector-field visualization using reusable arrow glyphs.
By animating the arrowhead along the shaft of each glyph, the direction of a vector field can be conveyed dynamically within a single SVG file.

We also developed a lightweight browser-based viewer for the SVG files generated by \texttt{slisvg}.
The viewer allows users to load a local folder of SVG images and browse them using sliders for slice position and time step.
It therefore provides a simple workflow for inspecting large numbers of cross-sectional images from time-dependent three-dimensional simulations.
Because the viewer runs in a standard web browser, it does not require installation of a full-scale visualization application.

Our performance evaluation showed that, for SVG output, \texttt{slisvg} achieved shorter plot times, lower peak memory usage, and smaller file sizes than Matplotlib. 
However, at high grid resolutions, \texttt{slisvg}'s plot time was longer than that in the case where Matplotlib generated PNG files, and its output size was larger than that for PNG files generated by Matplotlib.
The viewer's memory usage increased substantially with arrow-glyph density.
In contrast, it depended only weakly on grid resolution when only contours were written in SVG files.
The measurements at a low grid resolution indicated that the number of SVG files did not much influence the memory usage.
For long-time high-resolution simulations, we therefore recommend that users place arrow glyphs in a slice much more sparsely than the computational grid.

The usefulness of this workflow has been demonstrated in a simulation study of magnetohydrodynamic dynamo action driven by laminar thermal convection in a regular tetrahedral container~\citep{kageyama2026self}.
In that study, \texttt{slisvg} was used for in situ visualization~\citep{Ma2007-bn} of scalar and vector fields, including temperature, velocity, and magnetic fields.
Typical runs of this simulation yield six slices of two vector fields and four scalar fields every $10^4$ time steps over a total of several million time steps, resulting in tens of thousands of images per run.
The use of \texttt{slisvg} keeps the total size of these generated images on the order of $1\,\mathrm{GB}$ per run owing to its compact representation.
In addition, the non-rectangular cross-sections of the tetrahedral domain provide a natural example in which the filled-contour and boundary-handling capabilities of \texttt{slisvg} are particularly useful.

Future development will focus on improving both the library and the viewer.
Possible extensions include interactive inspection of SVG elements, such as displaying contour levels when a contour path is selected, selectively showing or hiding contour levels, and modifying visual attributes in the browser.
Because SVG files preserve graphical elements as structured objects and the displayed SVG file is directly embedded as the \texttt{svg} element in the viewer, such interactions can be implemented using standard web technologies.
These extensions will further enhance the use of SVG as a lightweight and portable format for scientific visualization.

\section*{Declarations}

\subsection*{Funding}

This work was supported by JSPS KAKENHI Grant Numbers JP22K18703 and JP23K24859.

\subsection*{Competing Interests}

The authors have no relevant financial or non-financial interests to disclose.

\end{document}